\documentclass[a4paper,11pt]{article}

\usepackage{fullpage}
\usepackage{times}
\usepackage[utf8]{inputenc}
\usepackage{amsmath,amsthm,amssymb}
\usepackage{microtype}
\usepackage{booktabs}
\usepackage{natbib}
\usepackage{authblk}
\usepackage[hidelinks,pdfdisplaydoctitle]{hyperref}
\usepackage{cleveref}

\newtheorem{theorem}{Theorem}
\hypersetup{
  pdftitle={Monotonicity in the Fair Allocation of Indivisible Goods},
  pdfauthor={Yasushi Kawase, Ryoga Mahara, Warut Suksompong, Hanna Sumita}
}

\title{\textbf{Monotonicity in the Fair Allocation of Indivisible Goods}}

\author[1]{Yasushi Kawase}
\author[2]{Ryoga Mahara}
\author[3]{Warut Suksompong}
\author[4]{Hanna Sumita}

\affil[1]{Chuo University, Japan}
\affil[2]{University of Tokyo, Japan}
\affil[3]{National University of Singapore, Singapore}
\affil[4]{Institute of Science Tokyo, Japan}

\date{\vspace{-10mm}}

\begin{document}

\maketitle

\begin{abstract}
In the allocation of indivisible goods, monotonicity notions govern how agents' utilities change when extra goods or agents are added.
We show that any rule guaranteeing proportionality (or envy-freeness) up to a fixed number of goods and Pareto optimality violates both resource- and population-monotonicity.
On the other hand, we prove that a lexicographic refinement of the round-robin algorithm satisfies envy-freeness (or proportionality) up to one good, possible Pareto optimality, and both monotonicity notions.
\end{abstract}

\section{Introduction}
\label{sec:intro}

The fair allocation of scarce resources is a fundamental problem in economics \citep{BramsTa96,Moulin19}.
In many applications, these resources are \emph{indivisible goods} such as houses, cars, paintings, pieces of furniture, or tickets to sporting events.

How should one allocate indivisible goods fairly?
\citet{CaragiannisKuMo19} proposed using the \emph{maximum Nash welfare (MNW)} rule, which chooses an allocation that maximizes the product of the agents' utilities.
They showed that under additive utilities, MNW satisfies a fairness notion called \emph{envy-freeness up to one good (EF1)}: if an agent envies another agent, then the envy can be eliminated by removing some good from the latter agent's bundle.
In addition, MNW satisfies the efficiency notion of \emph{Pareto optimality (PO)}: there exists no other allocation that makes some agent better off and no agent worse off.
Despite these attractive properties, \citet{ChakrabortyScSu21} proved that MNW fails two basic monotonicity notions: \emph{resource-monotonicity} and \emph{population-monotonicity}.\footnote{This stands in contrast to the setting of \emph{divisible} goods, where MNW satisfies envy-freeness, PO, and both monotonicity notions \citep{SegalhaleviSz19}.}
Resource-monotonicity stipulates that when an extra good is added, no agent should become worse off, whereas population-monotonicity requires that when an extra agent is added, no existing agent should become better off.\footnote{Despite their intuitive appeal, these monotonicity notions have received relatively little attention in the literature on allocating indivisible goods \citep{SuksompongTe22,SuksompongTe23,BrandlSuTe26,CorenoBa26,Aziz27}.}
On the other hand, Chakraborty et al.~showed that another prominent fair allocation rule, the \emph{round-robin} algorithm, satisfies both monotonicity notions along with EF1.
The round-robin algorithm works by letting agents pick their favorite goods one at a time in a fixed cyclic order.
Nevertheless, round-robin does not satisfy PO \citep[p.~7]{CaragiannisKuMo19}.
Given these facts, \citet[Sec.~7]{ChakrabortyScSu21} raised a natural question: does there exist a rule satisfying EF1, PO, and either resource- or population-monotonicity?

In this note, we provide a negative answer to the question above, for both monotonicity notions.
Our impossibilities hold even when EF1 is weakened to \emph{envy-freeness up to $k$~goods (EF$k$)} for any fixed positive integer~$k$, and also to the weaker notion of \emph{proportionality up to $k$~goods (PROP$k$)} for any fixed~$k$.
PROP$k$ requires that each agent can obtain at least a $1/n$ fraction of her utility for the entire set of goods by adding at most $k$ goods to her bundle, where $n$ denotes the number of agents.
For resource-monotonicity, the impossibility holds for any fixed $n\ge 3$; in the case of two agents, we present a rule that satisfies EF1, PO, and resource-monotonicity.
For an arbitrary number of agents, we show that a lexicographic refinement of the round-robin algorithm satisfies EF1 and both monotonicity notions together with a weakening of PO called \emph{possible PO},\footnote{See the definition in \Cref{sec:prelim}. This notion has also been called \emph{SD-efficiency} \citep{AzizBiLa16} and \emph{ordinal efficiency} \citep{Bogomolnaia26}.} which requires PO only with respect to some utilities consistent with the agents' rankings over individual goods.

\section{Preliminaries}
\label{sec:prelim}

Let $N = \{1,\dots,n\}$ be the set of agents and $G = \{g_1,\dots,g_m\}$ be the set of goods.
These sets, and hence their sizes $n$ and~$m$, may change, as extra agents or goods may be added.
A \emph{bundle} is a (possibly empty) subset of~$G$.
Each agent $i \in N$ has a \emph{utility function} $u_i\colon 2^G \to \mathbb{R}_{\geq 0}$; for a single good $g \in G$, we write $u_i(g)$ instead of $u_i (\{g\})$. 
We assume that the utility functions are additive, that is, $u_i (G') = \sum_{g \in G'} u_i (g)$ for all $i \in N$ and $G' \subseteq G$. 
A \emph{profile} consists of the set of agents~$N$, the set of goods~$G$, and the utility functions $(u_i)_{i\in N}$.

An \emph{allocation} $A = (A_1,\dots,A_n)$ is an ordered partition of~$G$ into $n$~bundles, where $A_i$ is allocated to agent~$i$ for each $i\in N$.
We now define the fairness and efficiency notions that we consider.
\begin{itemize}
\item For any positive integer~$k$, an allocation~$A$ satisfies \emph{envy-freeness up to $k$~goods (EF$k$)} if for every pair of agents $i,j\in N$, there exists $B\subseteq A_j$ with $|B| \le k$ such that $u_i(A_i) \ge u_i(A_j\setminus B)$.

\item For any positive integer~$k$, an allocation~$A$ satisfies \emph{proportionality up to $k$~goods (PROP$k$)} if 
for each $i\in N$, there exists $B\subseteq G\setminus A_i$ with $|B|\le k$ such that $u_i(A_i\cup B)\ge u_i(G)/n$.
Note that EF$k$ implies PROP$k$ for any~$k$.\footnote{Indeed, if $B$ consists of the $\min\{k,|G\setminus A_i|\}$ most valuable goods for agent~$i$ in $G\setminus A_i$, then EF$k$ gives $u_i(A_j)\le u_i(A_i\cup B)$ for every $j\in N$, and averaging over~$j$ yields $u_i(G)/n\le u_i(A_i\cup B)$.}

\item An allocation~$A'$ \emph{Pareto dominates} an allocation~$A$ (or is a \emph{Pareto improvement} of~$A$) if $u_i(A'_i) \ge u_i(A_i)$ for all $i\in N$, with the inequality being strict for at least one~$i\in N$.
An allocation~$A$ satisfies \emph{Pareto optimality (PO)} if no other allocation Pareto dominates it.
\item An allocation~$A$ satisfies \emph{possible PO} if it satisfies PO with respect to some utility functions that induce the same rankings over individual goods as the original utility functions $(u_i)_{i\in N}$.
Equivalently, $A$ satisfies possible PO if there is no other allocation~$A'$ such that for every $(i,g)\in N\times G$, the number of goods $\overline{g} \in A'_i$ such that $u_i(\overline{g}) \ge u_i(g)$ is at least the corresponding number for $A_i$, and the inequality is strict for at least one pair $(i,g)\in N\times G$ \citep[Thm.~7]{AzizBiLa16}.
\end{itemize}

A \emph{rule} maps any profile to an allocation.
We say that a rule~$f$ satisfies
\begin{itemize}
\item \emph{EF$k$} (resp., \emph{PROP$k$}, \emph{PO}, \emph{possible PO}) if every allocation returned by it satisfies EF$k$ (resp., PROP$k$, PO, possible PO);
\item \emph{resource-monotonicity} if for any profiles $P,P'$ such that $P'$ can be obtained from~$P$ by adding one extra good, each agent receives at least as high utility in $f(P')$ as in~$f(P)$;
\item \emph{population-monotonicity} if for any profiles $P,P'$ such that $P'$ can be obtained from~$P$ by adding one extra agent, each original agent receives no higher utility in $f(P')$ than in~$f(P)$.
\end{itemize}
For resource-monotonicity, we will sometimes consider rules that take only profiles with a specific number of agents.
For population-monotonicity, we assume that each agent has a unique identifier that is available to the rule and remains fixed across profiles.

\section{Results}

We first show that neither monotonicity notion is compatible with PROP$k$ (and therefore EF$k$) and PO.\footnote{Any two of the three properties are compatible.
MNW satisfies EF1 and PO, and round-robin satisfies EF1 and both monotonicity notions.
Assigning each good to an agent who values it most, breaking ties by a fixed priority order, satisfies PO and both monotonicity notions.}
We use the fact that under PROP$k$, if $u_i(g)\le c$ for every $g\in G$, then $u_i(A_i)\ge u_i(G)/n-kc$.

\begin{theorem}
\label{thm:negative-resmon}
Fix positive integers $n\ge 3$ and $k$.
There does not exist a rule for $n$ agents that satisfies PROP$k$, PO, and resource-monotonicity.
The same statement holds when PROP$k$ is replaced by EF$k$.
\end{theorem}

\begin{proof}
Since EF$k$ implies PROP$k$, it suffices to prove the claim for PROP$k$.

Suppose for contradiction that such a rule~$f$ exists.
Let $r=n(k+2) \ge 9$, and consider a good~$g$ that yields utility~$2r$ to every agent.
Assume without loss of generality that $f$ allocates~$g$ to agent~$1$ when $g$ is the only good.
Consider two disjoint sets $G_2$ and $G_3$ of $r$ other goods each.
For $i\in\{2,3\}$, each good in~$G_i$ yields utility~$r$ to agent~$1$, utility~$1$ to agent~$i$, and utility~$0$ to all other agents.

We claim that agent~$2$ receives~$g$ when the set of goods is $\{g\}\cup G_2\cup G_3$.
First, when the set of goods is~$G_2$, agent~$2$'s utility is at least $r/n-k=2$ by PROP$k$.
By resource-monotonicity, her utility is still at least~$2$ when $g$ is added.
If agent~$1$ received~$g$ in this case, then agent~$2$ would hold at least two goods from~$G_2$, and exchanging two of them for~$g$ would leave agent~$1$ indifferent while making agent~$2$ better off, contradicting PO.
Hence, agent~$1$ does not receive~$g$ when the set of goods is $\{g\}\cup G_2$.

Next, start with only~$g$ and add the goods in~$G_2$ one at a time.
Since agent~$1$ holds~$g$ initially but not when all goods in~$G_2$ have been added, there must exist a step at which she loses~$g$.
Because $g$ yields utility~$2r$ to agent~$1$ while each good in~$G_2$ yields utility~$r$ to her, resource-monotonicity requires her to hold at least two more goods from~$G_2$ after this step than before.
By PO, only agents $1$ and~$2$ can receive goods from~$G_2$.
Since only one good is added at this step, agent~$2$ must hold fewer goods from~$G_2$ after this step than before.
As she did not hold~$g$ before this step, resource-monotonicity requires her to receive~$g$ at this step.
Adding the remaining goods in $G_2\cup G_3$ one at a time cannot decrease agent~$2$'s utility below $u_2(g)=2r$, whereas $u_2(G_2\cup G_3)=r$.
Thus, agent~$2$ still holds~$g$ when the set of goods is $\{g\}\cup G_2\cup G_3$, as claimed.

Since the allocation returned by~$f$ does not depend on the order in which the goods are added, exchanging the roles of agents $2$ and~$3$ in the argument above shows that agent~$3$ also receives~$g$ when the set of goods is $\{g\}\cup G_2\cup G_3$, a contradiction.
\end{proof}

\begin{theorem}
\label{thm:negative-popmon}
Fix a positive integer~$k$.
There does not exist a rule that satisfies PROP$k$, PO, and population-monotonicity.
The same statement holds when PROP$k$ is replaced by EF$k$.
\end{theorem}

\begin{proof}
Since EF$k$ implies PROP$k$, it suffices to prove the claim for PROP$k$.

Suppose for contradiction that such a rule~$f$ exists.
Let $r=180k$ and $\varepsilon=1/(6r+2)$.
In the initial profile~$P$, the set of agents is $N_1\cup N_2$ with $N_1=\{1,\dots,2r\}$ and $N_2=\{2r+1,\dots,60r\}$, where the agents in~$N_1$ are grouped into the $r$ pairs $\{1,2\},\{3,4\},\dots,\{2r-1,2r\}$.
There are $231r^2$ ``type-$\alpha$'' goods and $18r^2$ ``type-$\beta$'' goods.
The type-$\beta$ goods consist of $6r$ \emph{personal goods} for each agent in~$N_1$, one \emph{shared good} for each of the $r$ pairs, and $6r^2-r$ \emph{spare goods}.
Every agent (including the extra agents introduced below) has utility~$2$ for each type-$\alpha$ good.
Each agent in~$N_2$ has utility~$1$ for every type-$\beta$ good, whereas each agent in~$N_1$ has utility $1+\varepsilon$ for each of her $6r$ personal goods and her pair's shared good, and utility~$0$ for all other type-$\beta$ goods.
\Cref{tab:popmon} summarizes the construction, including the extra agents.

\begin{table}[t]
\centering
\setlength{\belowcaptionskip}{6pt}
\caption{The agents' utilities per good in the proof of \Cref{thm:negative-popmon}.}
\label{tab:popmon}
\setlength{\tabcolsep}{4.5pt}
\setlength{\aboverulesep}{0pt}
\setlength{\belowrulesep}{0pt}
\renewcommand{\arraystretch}{1.15}
\begin{tabular}{@{}cc|cccccccccc@{}}
\toprule
& & & \multicolumn{9}{c@{}}{type-$\beta$} \\
\cmidrule(l){4-12}
& & & \multicolumn{5}{c}{personal} & \multicolumn{3}{c}{shared} & \\
\cmidrule(lr){4-8} \cmidrule(lr){9-11}
& & type-$\alpha$ & $1$ & $2$ & $\cdots$ & $2r-1$ & $2r$ & $\{1,2\}$ & $\cdots$ & $\{2r-1,2r\}$ & spare \\
\midrule[0.2pt]
\multicolumn{2}{@{}c|}{Number of goods} & $231r^2$ & $6r$ & $6r$ & $\cdots$ & $6r$ & $6r$ & $1$ & $\cdots$ & $1$ & $6r^2-r$ \\
\midrule[\heavyrulewidth]
& $1$ & $2$ & $1+\varepsilon$ & $0$ & $\cdots$ & $0$ & $0$ & $1+\varepsilon$ & $\cdots$ & $0$ & $0$ \\
& $2$ & $2$ & $0$ & $1+\varepsilon$ & $\cdots$ & $0$ & $0$ & $1+\varepsilon$ & $\cdots$ & $0$ & $0$ \\
$N_1$ & $\vdots$ & $\vdots$ & $\vdots$ & $\vdots$ & $\ddots$ & $\vdots$ & $\vdots$ & $\vdots$ & $\ddots$ & $\vdots$ & $\vdots$ \\
& $2r-1$ & $2$ & $0$ & $0$ & $\cdots$ & $1+\varepsilon$ & $0$ & $0$ & $\cdots$ & $1+\varepsilon$ & $0$ \\
& $2r$ & $2$ & $0$ & $0$ & $\cdots$ & $0$ & $1+\varepsilon$ & $0$ & $\cdots$ & $1+\varepsilon$ & $0$ \\
\midrule[0.2pt]
& $2r+1$ & $2$ & $1$ & $1$ & $\cdots$ & $1$ & $1$ & $1$ & $\cdots$ & $1$ & $1$ \\
$N_2$ & $\vdots$ & $\vdots$ & $\vdots$ & $\vdots$ & $\vdots$ & $\vdots$ & $\vdots$ & $\vdots$ & $\vdots$ & $\vdots$ & $\vdots$ \\
& $60r$ & $2$ & $1$ & $1$ & $\cdots$ & $1$ & $1$ & $1$ & $\cdots$ & $1$ & $1$ \\
\midrule[0.2pt]
& $60r+1$ & $2$ & \multicolumn{5}{c}{$2$ or $0$} & $0$ & $\cdots$ & $0$ & $0$ \\
Extra & $\vdots$ & $\vdots$ & \multicolumn{5}{c}{$\vdots$} & $\vdots$ & $\vdots$ & $\vdots$ & $\vdots$ \\
& $66r$ & $2$ & \multicolumn{5}{c}{$2$ or $0$} & $0$ & $\cdots$ & $0$ & $0$ \\
\bottomrule
\end{tabular}
\end{table}

We refer to the integer part of an agent's utility as her \emph{score}.
Since the agents in~$N_2$ have positive utility for every good, PO implies that $f$ always allocates every good to an agent with positive utility for it.
Since $(6r+1)\varepsilon<1$, the score of each agent in $N_1\cup N_2$ is therefore twice the number of type-$\alpha$ goods plus the number of type-$\beta$ goods that she holds.
In particular, the sum of all agents' scores in $f(P)$ is $2\cdot 231r^2+18r^2=480r^2$, which is also the utility of each agent in~$N_2$ for the entire set of goods.
Since no agent has utility more than~$2$ for any good, PROP$k$ implies that the score of each agent in~$N_2$ in $f(P)$ is at least $480r^2/(60r)-2k=8r-2k$.
The total score of the $r$ pairs of agents in~$N_1$ is therefore at most $480r^2-58r(8r-2k)=16r^2+116kr$, and hence some pair $\{i,j\}$ has combined score (i.e., the sum of their scores) at most $16r+116k$.

We will add $6r$ \emph{extra agents} $60r+1,\dots,66r$ one after another and show that the combined score of $i$ and~$j$ decreases by at least~$1$ in every two consecutive steps.
This combined score will then be at most $16r+116k-3r=2456k<2516k=2(7r-2k)$ at the end.
This is a contradiction because at every stage, including the initial one, there are at most $66r$ agents, each of whom has utility at most~$2$ for each good and utility $2\cdot 231r^2=66r\cdot 7r$ for the type-$\alpha$ goods alone, and hence PROP$k$ implies that every agent has utility, and thus also score, at least $7r-2k$.

At each step, we select one or both of $i$ and~$j$, as specified later below.
For each selected agent, we choose one of her $6r$ personal goods that has not been chosen at any earlier step.
We then add an extra agent who has utility~$2$ for each type-$\alpha$ good and each good chosen at this step, and utility~$0$ for all other type-$\beta$ goods.
At every stage, we call the personal goods that have not been chosen yet \emph{remaining}.
For each $h\in\{i,j\}$, let $d_h$ be the number of type-$\beta$ goods held by~$h$ minus the number of remaining personal goods of~$h$.
We claim that at every stage, regardless of how the agents are selected, either $d_i=d_j=0$, or one of $d_i$ and~$d_j$ is equal to~$1$ and the other is at most~$0$.

Since each agent outside~$N_2$ has utility at most $(6r+1)(1+\varepsilon)<6r+2<7r-2k$ for the set of all type-$\beta$ goods, she always holds a type-$\alpha$ good.
Consequently, each extra agent holds every personal good that she values positively.
Indeed, any other agent has utility at most $1+\varepsilon$ for such a good.
If another agent held it, then exchanging it for a type-$\alpha$ good of the extra agent would make that agent better off and leave the extra agent indifferent, contradicting PO.
Hence, the only type-$\beta$ goods that $h\in\{i,j\}$ can hold are the shared good of $\{i,j\}$ and her remaining personal goods.
This implies that $d_h\le 1$, where equality holds only if $h$ holds the shared good and all of her remaining personal goods.
In particular, equality holds for at most one of $i$ and~$j$.

Assume for contradiction that the claim fails at some stage, which means that $d_i,d_j\le 0$ and one of them, say~$d_i$, is negative.
Since the $6r^2-r>58r$ spare goods are all held by the $58r$ agents in~$N_2$, some agent $\ell\in N_2$ holds at least two type-$\beta$ goods.
By PO, each remaining personal good of $i$ or~$j$ that its owner does not hold is held by an agent in~$N_2$.
If $i$ or~$j$ holds the shared good, let her exchange it for such a personal good of hers, which exists because $d_i,d_j\le 0$.
Then, agents in~$N_2$ hold the shared good and, because $d_i<0$, also a remaining personal good of~$i$.
Let them exchange type-$\beta$ goods among themselves so that agent~$\ell$ holds both of these goods.
No agent's utility has changed by these exchanges.
If $\ell$ now gives the two goods to~$i$ in exchange for a type-$\alpha$ good, then $\ell$ is indifferent, while $i$'s utility increases by $2(1+\varepsilon)-2=2\varepsilon$, contradicting PO.
This proves the claim.

We now specify the selection and show the desired decrease.
By population-monotonicity, neither $i$'s nor $j$'s score increases when an extra agent arrives.
Suppose that both scores remain unchanged at some step, and consider each $h\in\{i,j\}$.
Since $h$'s score is twice the number of type-$\alpha$ goods plus the number of type-$\beta$ goods that she holds, the parity of the latter number does not change.
The number of type-$\beta$ goods held by~$h$ also does not increase, as otherwise $h$'s utility would increase (since each type-$\beta$ good held by~$h$ yields utility $1+\varepsilon$ to her), contradicting population-monotonicity.
Moreover, the number of remaining personal goods of~$h$ decreases by~$1$ if $h$ is selected, and is unchanged otherwise.
Hence, if $h$ is selected, then $d_h$ changes parity.
Otherwise, $d_h$ does not increase, and its parity does not change.

This leads to the following selection at each step.
If $d_i$ or~$d_j$ is even, we select every $h\in\{i,j\}$ for which $d_h$ is even.
If both scores remain unchanged at this step, then both $d_i$ and~$d_j$ are odd after the step.
If both $d_i$ and~$d_j$ are odd, then by the claim, one of them, say~$d_i$, is equal to~$1$ and the other is negative, and we select~$i$.
Suppose for contradiction that neither score decreases at this step.
As shown in the previous paragraph, $d_i$ changes parity because $i$ is selected, and $d_j$ does not increase because $j$ is not selected.
Hence, $d_i$ becomes at most~$0$, as $d_i\le 1$ always holds, and $d_j$ remains negative.
This contradicts the claim, and hence at least one of the two scores decreases.
Thus, the combined score of $i$ and~$j$ decreases by at least~$1$ in every two consecutive steps, which completes the proof.
\end{proof}

We proceed to our positive results.
First, we show that the condition $n\ge 3$ in \Cref{thm:negative-resmon} is necessary.\footnote{For $n=1$, allocating all goods to the single agent trivially satisfies EF1, PO, and resource-monotonicity.}
To this end, consider the following rule for agents $1$ and~$2$.
Each good for which at most one agent has positive utility is assigned to the agent who has positive utility for it, or to agent~$1$ if there is no such agent.
For each bundle~$S$, let $w(S)=u_1(S)+u_2(S)$.
Among all allocations $(A_1,A_2)$ of the remaining goods that satisfy PO, the rule chooses one that maximizes $\min\{w(A_1),w(A_2)\}$, breaking ties in favor of larger $u_2(A_2)$ and any remaining ties by a fixed rule.

\begin{theorem}
\label{thm:positive-two}
There exists a rule for $n=2$ agents that satisfies EF1, PO, and resource-monotonicity.
\end{theorem}

\begin{proof}
We show that the rule described above satisfies the desired properties.
Assigning the goods for which at most one agent has positive utility as specified preserves PO and EF1, and adding such a good does not affect how the other goods are allocated.
Hence, we may assume that both agents have positive utility for every good.

Let $A$ be the allocation returned by the rule for a set of goods~$G$.
Then, $A$ satisfies PO by the definition of the rule.
Let $i$ be one of the two agents, and let $j$ be the other agent.
We claim that every PO allocation~$B$ of~$G$ with $u_i(B_i)>u_i(A_i)$ satisfies
\begin{align}
w(B_j)\le w(A_i), \label{eq:two}
\end{align}
and that the inequality is strict if $i=2$.
Since $A$ satisfies PO and $u_i(B_i) > u_i(A_i)$, we have $u_j(B_j)<u_j(A_j)$, and hence $u_j(B_i)=u_j(G)-u_j(B_j)>u_j(G)-u_j(A_j)=u_j(A_i)$.
Therefore, $w(B_i)>w(A_i)$.
If $w(B_j)>w(A_i)$ also held, then we would have $\min\{w(B_1),w(B_2)\}>w(A_i)\ge\min\{w(A_1),w(A_2)\}$, contradicting the choice of~$A$.
Hence, $w(B_j) \le w(A_i)$.
If $i=2$, then $w(B_j)=w(A_i)$ is also impossible, because the tie-breaking would favor~$B$ over~$A$.

\medskip
\noindent\underline{EF1}:
Suppose that agent~$i$ envies agent~$j$, that is, $u_i(A_i)<u_i(A_j)$.
Consider all allocations~$B$ of~$G$ with $u_i(B_i)>u_i(A_i)$.
The allocation $(A_2,A_1)$ obtained by exchanging the two bundles of~$A$ is one of them, because $u_i(A_j)>u_i(A_i)$.
Among these allocations, choose~$B$ that maximizes $u_j(B_j)$, breaking ties in favor of larger $u_i(B_i)$.
Then, $B$ satisfies PO.
Moreover, since agent~$j$ receives~$A_i$ in $(A_2,A_1)$, the maximality of $u_j(B_j)$ implies $u_j(B_j)\ge u_j(A_i)$.
Combining this inequality with \eqref{eq:two}, we obtain
\[
u_i(B_j)=w(B_j)-u_j(B_j)\le w(A_i)-u_j(A_i)=u_i(A_i)<u_i(A_j).
\]
Hence, there exists a good $g\in A_j\setminus B_j$.
Moving~$g$ from~$B_i$ to~$B_j$ increases the utility of agent~$j$.
By the choice of~$B$, we have $u_i(B_i\setminus\{g\})\le u_i(A_i)$, or equivalently, $u_i(B_j\cup\{g\})\ge u_i(A_j)$.
Therefore, $u_i(A_j\setminus\{g\})\le u_i(B_j)\le u_i(A_i)$, and hence $A$ satisfies EF1.

\medskip
\noindent\underline{Resource-monotonicity}:
Let $A'$ be the allocation returned by the rule when a good~$g$ is added to~$G$.
Suppose for contradiction that agent~$i$ becomes worse off, that is, $u_i(A'_i)<u_i(A_i)$.
Since $A'$ satisfies PO, we have $u_j(A'_j)>u_j(A_j\cup\{g\})$, and hence $u_j(A'_i)<u_j(A_i)$.
Therefore, $w(A'_i)<w(A_i)$.

Let $C$ be the allocation of~$G\cup\{g\}$ with $C_i=A_i$ and $C_j=A_j\cup\{g\}$.
We will use the fact that removing~$g$ from a PO allocation of~$G\cup\{g\}$ yields a PO allocation of~$G$, because returning~$g$ to its owner would turn a Pareto improvement of the latter allocation into a Pareto improvement of the former allocation.

Suppose first that $C$ satisfies PO.
Since $u_i(C_i)=u_i(A_i)>u_i(A'_i)$, applying \eqref{eq:two} to~$C$ with $G$ and~$A$ replaced by $G\cup\{g\}$ and~$A'$ yields
\begin{align}
w(C_j)\le w(A'_i). \label{eq:two-upper}
\end{align}
Let $B$ be the PO allocation of~$G$ obtained from~$A'$ by removing~$g$.
Since $u_j(A'_j)>u_j(A_j\cup\{g\})$, we have $u_j(B_j)=u_j(A'_j\setminus\{g\})\ge u_j(A'_j)-u_j(g)>u_j(A_j)$.
Applying \eqref{eq:two} to~$B$ with $i$ and~$j$ exchanged, we obtain $w(B_i)\le w(A_j)$.
Hence, we have
\begin{align}
w(A'_i)\le w(B_i)+w(g)\le w(A_j)+w(g)=w(C_j). \label{eq:two-lower}
\end{align}
Recall that the inequality in \eqref{eq:two} is strict if $i=2$, and hence it is strict with $i$ and~$j$ exchanged if $j=2$.
If $i=2$, then the inequality in \eqref{eq:two-upper} is strict, which contradicts \eqref{eq:two-lower}.
If $j=2$, then the second inequality in \eqref{eq:two-lower} is strict, which contradicts \eqref{eq:two-upper}.

Suppose now that $C$ does not satisfy PO, and let $D$ be a PO allocation that Pareto dominates~$C$.
If $g\in D_j$, then removing~$g$ from~$D$ would yield a Pareto improvement of~$A$, which is impossible.
Hence, $g\in D_i$.
Since $u_i(D_i)\ge u_i(C_i) = u_i(A_i)>u_i(A'_i)$, applying \eqref{eq:two} to~$D$ with $G$ and~$A$ replaced by $G\cup\{g\}$ and~$A'$ yields $w(D_j)\le w(A'_i)<w(A_i)$.
Let $B$ be the PO allocation of~$G$ obtained from~$D$ by removing~$g$.
Then, $u_j(B_j)=u_j(D_j)\ge u_j(C_j) = u_j(A_j\cup\{g\})>u_j(A_j)$.
Applying \eqref{eq:two} to~$B$ with $i$ and~$j$ exchanged, we obtain $w(B_i)\le w(A_j)$.
Since $w(B_i)+w(B_j)=w(G)=w(A_i)+w(A_j)$, we have $w(D_j)=w(B_j)\ge w(A_i)$, a contradiction.

Therefore, the rule satisfies resource-monotonicity.
\end{proof}

Next, for an arbitrary number of agents, we show that EF1 and both monotonicity notions can be achieved together with possible PO.
To this end, we consider a variant of the round-robin algorithm proposed by \citet[Alg.~1]{IgarashiKaSu24}, which we refer to as the \emph{lexicographic round-robin} algorithm.\footnote{\citet{IgarashiKaSu24} considered this algorithm in a more general ``two-sided'' setting where the goods can also have preferences over the agents.
They also showed that the algorithm can be implemented in polynomial time.}
Fix a priority order over all potential agents, and cycle through the agents present in the profile according to this order.
For $q\in\{1,\dots,m\}$, denote by $\pi(q)$ the agent who takes the $q$th turn; in particular, if $N=\{1,\dots,n\}$ and the agents are ordered by index, then $\pi(q)=((q-1)\bmod n)+1$.
Among all permutations $(a_1,\dots,a_m)$ of the goods in~$G$, the algorithm chooses one that lexicographically maximizes
\[
    \bigl(u_{\pi(1)}(a_1), u_{\pi(2)}(a_2), \dots, u_{\pi(m)}(a_m)\bigr),
\]
breaking any remaining ties by a fixed rule, and assigns $a_q$ to agent~$\pi(q)$ for each $q\in\{1,\dots,m\}$.
Observe that all lexicographically optimal permutations yield the same utility at every turn, and at each turn the agent receives a favorite remaining good (otherwise, swapping her good with a strictly preferred good assigned at a later turn would lexicographically improve the utility sequence).
Note that any allocation that can be obtained by the lexicographic round-robin algorithm is also attainable by the standard round-robin algorithm, but the converse may not hold.\footnote{For instance, consider a profile with $n=2$ agents, where agent~$1$ picks first, and $m=2$ goods such that $u_1(g_1)=u_1(g_2)=u_2(g_1)=1$ and $u_2(g_2)=0$.
The allocation that assigns $g_1$ to agent~$1$ and $g_2$ to agent~$2$ can be produced by standard round-robin, but not by lexicographic round-robin.}%
\textsuperscript{,}\footnote{The monotonicity proofs of \citet[Thms.~3.4 and~3.5]{ChakrabortyScSu21} for standard round-robin rely on consistent tie-breaking across profiles and do not directly apply to lexicographic round-robin, since later turns may affect how a tie at an earlier turn is resolved.}

\begin{theorem}
\label{thm:positive}
The lexicographic round-robin algorithm satisfies EF1, possible PO, resource-monotonicity, and population-monotonicity.
\end{theorem}

\begin{proof}
Since every outcome of lexicographic round-robin is attainable by standard round-robin, the algorithm satisfies EF1.\footnote{See also Corollary~3.3 of \citet{IgarashiKaSu24}.}

\medskip
\noindent\underline{Possible PO}:
Suppose for contradiction that an allocation~$A'$ improves upon the allocation~$A$ returned by the algorithm according to the counting criterion in \Cref{sec:prelim}.
Taking a least preferred good in~$G$ for each agent yields $|A'_i|\ge |A_i|$ for every agent $i\in N$, and hence equality must hold for all~$i$.
Assigning each agent's goods in~$A'$ to her turns in non-increasing order of utility, as in~$A$, would yield at least as high utility at every turn and strictly higher utility at some turn, contradicting lexicographic optimality.

\medskip
\noindent\underline{Resource-monotonicity}:
We prove a slightly stronger statement.
Consider the same lexicographic maximization for an arbitrary sequence of turns $\pi(1),\dots,\pi(m)$, not necessarily generated by round-robin.
Suppose that we add an extra good~$g$ to~$G$ and append a turn for an arbitrary agent $\pi(m+1)$.
Let $(a_1,\dots,a_m)$ and $(b_1,\dots,b_{m+1})$ be any lexicographically optimal permutations of the goods before and after the addition, respectively.
We claim that
\begin{align}
    u_{\pi(q)}(a_q) \le u_{\pi(q)}(b_q)
    \qquad\text{for all } q\in\{1,\dots,m\}. \label{eq:turn}
\end{align}
For round-robin, this claim immediately implies resource-monotonicity by additivity and nonnegativity of the utilities.

We prove the claim by induction on~$m$.
The base case $m=0$ is trivial.
For the induction step, suppose that $m\ge 1$ and the claim holds for every sequence of $m-1$ turns.
Let $p$ be the unique index such that $b_p=g$.
By lexicographic optimality, we have $u_{\pi(q)}(a_q)=u_{\pi(q)}(b_q)$ for all $q<p$, since both $(a_1,\dots,a_{p-1})$ and $(b_1,\dots,b_{p-1})$ consist only of goods in~$G$ and can therefore be extended to a feasible permutation in either profile.
If $p=m+1$, we are done.
Otherwise, since $(a_1,\dots,a_m,g)$ is a feasible permutation of $G\cup\{g\}$ and yields the same utilities as $(b_1,\dots,b_{m+1})$ at all turns before turn~$p$, lexicographic optimality implies that $u_{\pi(p)}(a_p)\le u_{\pi(p)}(b_p)$, which means that \eqref{eq:turn} holds at turn~$p$ as well.

Next, delete turn~$p$ together with its assigned good from each of the two profiles.
Both resulting permutations are still lexicographically optimal, since any improvement would be preserved upon reinserting the deleted turn with its good.
Observe that the remaining sets of goods are $G\setminus\{a_p\}$ and~$G$, respectively.
Thus, the larger reduced profile is obtained from the smaller one by adding one extra good, namely~$a_p$, and appending one turn for agent~$\pi(m+1)$.
Since the smaller profile has $m-1$ turns, the induction hypothesis yields \eqref{eq:turn} for all $q\in\{p+1,\dots,m\}$, as desired.

\medskip
\noindent\underline{Population-monotonicity}:
Suppose that an agent~$j$ leaves a profile with $n\ge 2$ agents.
Delete all turns of agent~$j$ together with the goods assigned to her.
Since the priority order over agents is fixed, the remaining turns form a prefix of the round-robin sequence for the remaining agents.
The resulting assignment is still lexicographically optimal, since any improvement would be preserved upon reinserting the deleted turns with their goods.
Restore the deleted goods one at a time, each time appending the next turn in the round-robin sequence for the remaining agents.
By \eqref{eq:turn} and nonnegativity, no remaining agent becomes worse off.
Therefore, the algorithm satisfies population-monotonicity.
\end{proof}

In addition to satisfying the properties listed in~\Cref{thm:positive}, the lexicographic round-robin algorithm also produces a \emph{balanced} allocation, that is, the numbers of goods allocated to any two agents differ by at most~$1$.

\subsection*{Acknowledgments}

This work was partially supported by the Ministry of Education, Singapore, under the Academic Research Fund Tier 1 (FY 2026) grant number 251RES2604,
by JST ERATO grant number JPMJER2301,
by JSPS KAKENHI grant numbers JP25K00137, JP26K02867, JP26K14718, and JP26K21171, and by an NUS Start-up Grant.

\subsection*{Declaration of Generative AI Use}

ChatGPT Astra was used to help derive the proofs of \Cref{thm:negative-resmon,thm:negative-popmon,thm:positive-two}.
The authors take full responsibility for the content.

\bibliographystyle{plainnat}
\bibliography{main}

\end{document}